\documentclass[conference]{IEEEtran}

\usepackage[T1]{fontenc}
\usepackage[utf8]{inputenc}
\usepackage{microtype}
\usepackage{booktabs}
\usepackage{amsmath}
\usepackage{multirow}
\usepackage{array}
\usepackage{graphicx}
\usepackage{xcolor}
\usepackage{listings}
\usepackage{tikz}
\usetikzlibrary{arrows.meta,positioning,fit,calc,shapes.geometric}
\usepackage{url}
\usepackage{cite}
\usepackage{flushend}
\usepackage{enumitem}
\usepackage[vlined, plain]{algorithm2e}

\definecolor{jsonblue}{RGB}{36,113,163}
\definecolor{jsonred}{RGB}{162,57,43}
\definecolor{jsongreen}{RGB}{30,132,73}
\definecolor{jsongray}{RGB}{232, 232, 232}
\lstdefinelanguage{json}{
    basicstyle=\ttfamily\small,
    numbers=left,
    numberstyle=\scriptsize\color{jsonblue},
    stepnumber=1,
    numbersep=2pt,
    showstringspaces=false,
    breaklines=true,
    backgroundcolor=\color{jsongray},
    tabsize=2,
    captionpos=b,
    string=[s]{"}{"},
    stringstyle=\color{jsonred},
    morekeywords={true,false,null},
    keywordstyle=\color{jsonblue}\bfseries
}

\DontPrintSemicolon

\SetKwSty{kwstyle}
\SetFuncSty{kwstyle}
\SetAlCapNameFnt{\normalfont}
\SetAlCapFnt{\normalfont}
\SetAlCapSty{textnormal}

\title{XBOM-based cross-layer context discovery for cloud continuum security}

\IEEEoverridecommandlockouts

\author{
\IEEEauthorblockN{
Daniele Canavese,
Matteo Repetto
}
\IEEEauthorblockA{
CNR-IMATI, Genoa, Italy
}
\thanks{\copyright~2026 IEEE. Personal use of this material is permitted. Permission from IEEE must be obtained for all other uses, in any current or future media, including reprinting/republishing this material for advertising or promotional purposes, creating new collective works, for resale or redistribution to servers or lists, or reuse of any copyrighted component of this work in other works.

This is the accepted version of the paper: D.~Canavese and M.~Repetto, ``XBOM-based Cross-Layer Context Discovery for Cloud Continuum Security,'' in \emph{2026 IEEE 17th International Conference on Cloud Computing Technology and Science (CloudCom)}, 2026. The final published version is available at IEEE Xplore: https://doi.org/10.1109/CloudCom71355.2026.00065.}
}

\begin{document}

\maketitle

\begin{abstract}
Security orchestration in the cloud continuum requires a current, machine-processable view of resources and their dependencies. Open Command and Control (OpenC2) standardizes commands sent to cyber-defense functions, but it does not define a general mechanism for discovering the heterogeneous context in which those functions operate. This paper presents XBOM-OpenC2, an actuator profile that returns an eXtended Bill of Materials (XBOM) of a network as a fully compatible CycloneDX document. Its implementation separates environment-specific collectors from format-independent orchestration and from CycloneDX serialization. We evaluated our implementation with 120 passing unit tests and validated its efficiency on a variety of (emulated and virtualized) scenarios, including IoT devices, Linux hosts, 5G, Kubernetes, and OpenStack networks. The results demonstrate the feasibility of standards-based cross-layer context discovery while identifying scalability, cross-domain identity reconciliation, freshness, and multi-format fidelity as areas requiring further investigation.
\end{abstract}


\section{Introduction}

Cloud, edge, telecommunications, and Internet-of-Things infrastructures are assembled from resources controlled by distinct platforms and administrative domains. A security orchestrator may need to reason simultaneously about a public-facing API (Application Programming Interface), the cloud-native workload that implements it, the host and overlay network that carries its traffic, and the virtual infrastructure beneath the host. The necessary information is available through platform APIs, configuration files, local operating-system state, and operator knowledge, but the resulting representations are typically vendor-specific and difficult to combine.

Open Command and Control (OpenC2) addresses a complementary interoperability problem. It defines a concise producer--consumer language in which an action is applied to a target under optional arguments and specifiers \cite{oasis-arch,oasis-lang}. Actuator profiles constrain this abstract language for particular classes of security functions. OpenC2 therefore provides a promising common control plane, yet effective command and control also requires context: a producer must know which resources exist, how they are identified, where they execute, and which dependencies or communication relationships connect them.

Bills of Materials (BOMs) provide standardized, machine-readable inventories. Software BOMs (SBOMs) and their generalization, eXtended BOMs (XBOMs), are increasingly used for supply-chain transparency, although empirical studies report limited and incomplete adoption \cite{nocera2023sbom}. The broader CycloneDX object model can represent software, hardware, dependencies, compositions, and extensible properties \cite{cyclonedx17}. These capabilities suggest that a XBOM can represent not only a build-time package list but also the operational topology of a cloud continuum. However, three issues still remain open. First, a remote controller needs a standardized operation for requesting the inventory. Second, data from heterogeneous collectors must be mapped into a common model without coupling every collector to a serialization format. Third, independently produced XBOMs must be linkable across layers and administrative boundaries. This paper presents \emph{XBOM-OpenC2}, an OpenC2 actuator profile and its implementation for remote, structured context discovery tackling these three issues. This work builds on the previously proposed Context Discovery Actuator (CTXD) \cite{tanzarella2025context} by Tanzarella et al., extending it from context-oriented service discovery toward a standardized, cross-layer XBOM representation suitable for heterogeneous infrastructures.

Our work makes four contributions:

\begin{enumerate}
    \item we defined an actuator profile that maps context discovery to the standard OpenC2 \lstinline{query} action, with an \lstinline{xbom} target, format selection, cache control, actuator addressing, and structured results;
    \item we established an extensible context model that separates identity, resource type, dependencies, and operational links, with a deterministic mapping to CycloneDX;
    \item we developed an implementation whose base actuator handles validation, caching, XBOM assembly, and serialization, while environment-specific sub-classes only discover services and links;
    \item we extensively tested our framework with a variety of  functional and performance tests.
\end{enumerate}

The source code is freely available online\footnote{\url{https://github.com/mattereppe/otupy}}.

The remainder of this paper is structured as follows. Section~\ref{sec:background} introduces the relevant background on OpenC2 and XBOM representations. Section~\ref{sec:profile} presents the XBOM-OpenC2 actuator profile, while Section~\ref{sec:implementation} describes the implementation architecture. Section~\ref{sec:evaluation} evaluates implementation correctness, cross-layer topology composition, and performance overhead. Section~\ref{sec:discussion} discusses the main limitations, security aspects, and threats to validity, while Section~\ref{sec:related} reviews the related work. Finally, Section~\ref{sec:conclusion} concludes the paper and outlines future research directions.

\section{Background}\label{sec:background}

This section introduces the standards and technologies underlying XBOM-OpenC2.

\subsection{OpenC2}

The OpenC2 architecture separates a \emph{producer}, which decides what cyber-defense action is required, from a \emph{consumer}, which validates the command and invokes an \emph{actuator}, a back-end component in charge of managing a security function \cite{oasis-arch}. The language specification defines the common command envelope and reusable actions, targets, arguments, and response fields \cite{oasis-lang}. Profiles specialize this vocabulary without changing its producer-consumer semantics. Messages may be carried over transfer protocols such as HTTPS \cite{oasis-https} or MQTT \cite{oasis-mqtt}.

The implementation builds upon Otupy, an implementation toolkit for the OpenC2 ecosystem. Otupy is a Python framework for implementing OpenC2 producers, consumers, profiles, encoders, and transfer protocols \cite{repetto2025otupy}. It uses typed data definitions and meta-serialization, allowing actuator developers to focus on domain logic. Our XBOM-OpenC2 implementation extends Otupy rather than introducing a separate protocol stack.

\subsection{CycloneDX}

SPDX (Software Package Data Exchange) is an international standard for exchanging software package and related metadata \cite{spdx5962}, while SWID (SoftWare IDentification) tags identify installed software throughout its lifecycle \cite{nist8060}. Both are valuable tools for software asset and supply-chain management, but the object model of CycloneDX offers greater extensibility by including a top-level dependency graph, external references, and arbitrary namespaced properties \cite{cyclonedx17}. These constructs are useful for an operational inventory containing virtual machines, containers, APIs, networks, and control-plane services.

Our selection does not imply that CycloneDX is the only viable representation. The implementation of our tool includes an internal representation and a format registry, allowing another serializer to be added, for example, to generate SPDX documents.

\section{Actuator profile}\label{sec:profile}

This section defines the XBOM-OpenC2 actuator profile, from its design requirements and command semantics to the intermediate context model, cross-XBOM linking mechanism, and processing invariants.

\subsection{Requirements}

The design of our approach was driven by six requirements:

\begin{enumerate}[label=\(\text{R}_{\arabic*}\), leftmargin=*]
    \item \emph{OpenC2 conformance.} Context retrieval should reuse an existing OpenC2 action and standard response status semantics.
    \item \emph{Collection independence.} Static files, cloud APIs, orchestration APIs, and local host inspection should produce the same abstract model.
    \item \emph{Representation independence.} Environment collectors should not depend on CycloneDX classes or JSON details.
    \item \emph{Cross-layer identity.} A resource observed by different actuators must be referenceable through a stable identifier.
    \item \emph{Extensibility.} New resource types, actuator implementations, and BOM formats should be addable without modifying existing collectors.
    \item \emph{Measurable overhead.} The cost of standards-compliant conversion, serialization, and reconstruction should be separated from the cost of resource discovery.
\end{enumerate}

\subsection{Command and response model}

The profile reuses the core OpenC2 \lstinline{query} action to request the construction of a network XBOM. The command has a special \lstinline{xbom} target that accepts an optional \lstinline{format} field; the current implementation defaults to \lstinline{cyclonedx}, but our approach is flexible enough to support multiple formats if needed. The profile also adds a Boolean \lstinline{cached} argument. When false, the actuator performs a fresh discovery cycle; when true, it may reuse previously generated XBOMs to speed up discovery, at the cost of a potentially outdated context. An actuator specifier carries an \lstinline{asset_id}, allowing a producer to address a concrete collector instance.

Listing~\ref{lst:xbom} shows an example of a \lstinline{query} command for requesting an XBOM to an actuator named \lstinline{xbom-kubernetes}.

\begin{lstlisting}[language=json, caption={Example XBOM request.}, label={lst:xbom}]
{
 "action":"query",
 "target":
    {"x-xbom:xbom":{"format":"cyclonedx"}},
 "args":{"cached":false},
 "actuator":
    {"x-xbom":{"asset_id":"xbom-kubernetes"}}
}
\end{lstlisting}

A successful response places the generated document under \lstinline{results.xbom}. The wrapper carries both the selected format and the serialized XBOM. This explicit discriminator is necessary because the producer must reconstruct the correct concrete XBOM class without out-of-band knowledge.

\subsection{Context model}

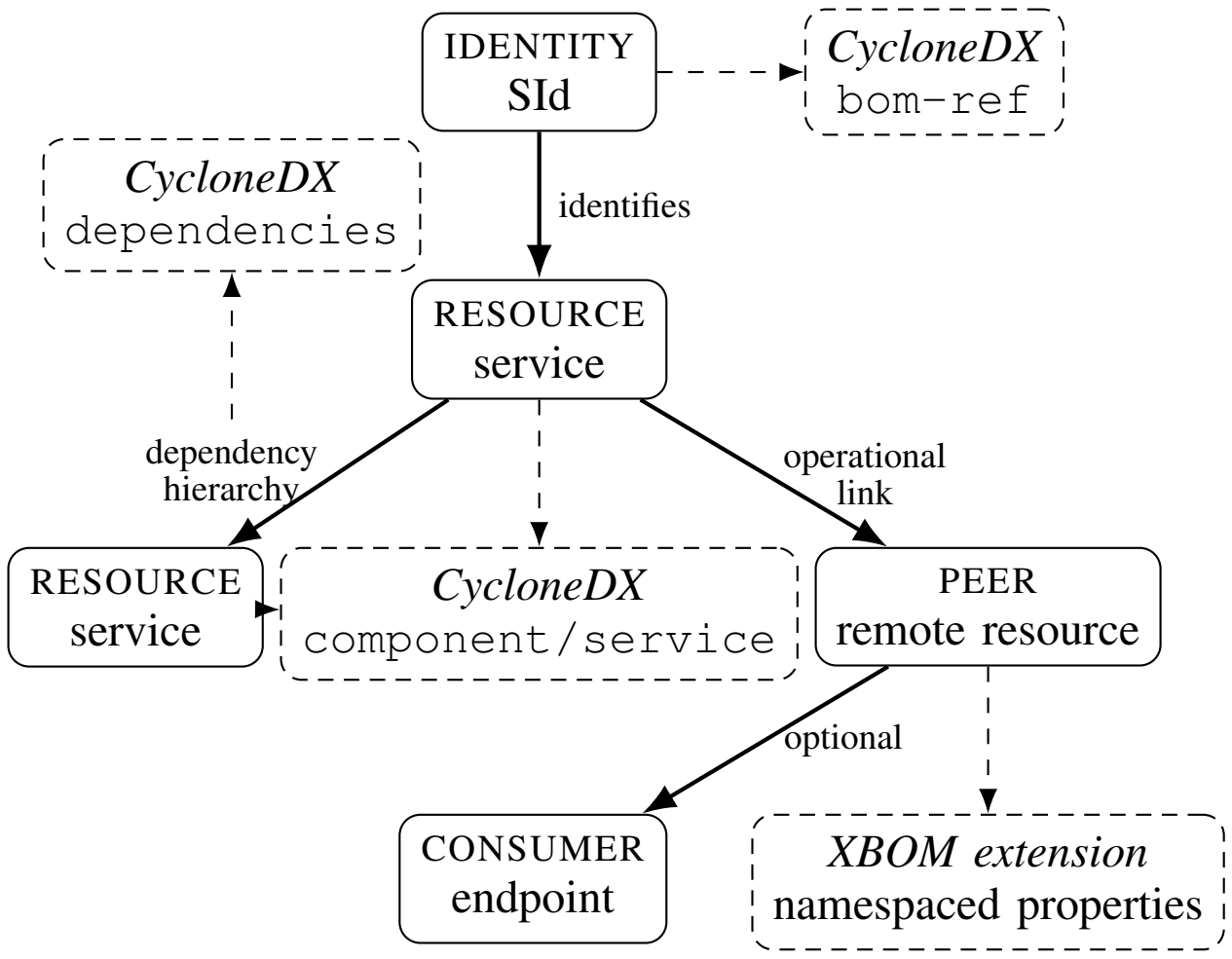
\begin{figure}[ht]
    \centering
    \begin{tikzpicture}[
        font=\small,
        >=Latex,
        box/.style={draw, rounded corners, align=center, inner sep=4pt},
        mapping/.style={box, densely dashed},
        relation/.style={->, thick},
        maparrow/.style={->, dashed}
    ]
        \node[box] (identity){\textsc{identity}\\SId};
        \node[box, below=of identity] (resource) {\textsc{resource}\\service};
        \node[box, below left=of resource] (depresource) {\textsc{resource}\\service};
        \node[box, below right=of resource] (peer) {\textsc{peer}\\remote resource};
        \node[box, below left=of peer] (consumer) {\textsc{consumer}\\endpoint};
        
        \draw[relation] (identity) -- node[right] {\scriptsize identifies} (resource);
        \draw[relation] (resource) -- node[left, align=center] (hierarchy) {\scriptsize dependency\\[-1mm] \scriptsize hierarchy} (depresource);
        \draw[relation] (resource) -- node[right, align=center] {\scriptsize operational\\[-1mm] \scriptsize link} (peer);
        \draw[relation] (peer) -- node[right] {\scriptsize optional} (consumer);
        
        \node[mapping, right=of identity] (bomref) {\emph{CycloneDX}\\\lstinline{bom-ref}};
        \node[mapping, below=of resource] (component) {\emph{CycloneDX}\\\lstinline{component/service}};
        \node[mapping, above=of hierarchy] (dependencies) {\emph{CycloneDX}\\\lstinline{dependencies}};
        \node[mapping, below=of peer] (properties) {\emph{XBOM extension}\\namespaced properties};
        
        \draw[maparrow] (identity) -- (bomref);
        \draw[maparrow] (resource) -- (component);
        \draw[maparrow] (depresource) -- (component);
        \draw[maparrow] (hierarchy) -- (dependencies);
        \draw[maparrow] (peer) -- (properties);
    \end{tikzpicture}
    \caption{Intermediate context model and its mapping to CycloneDX.}
    \label{fig:context-model}
    \end{figure}

The intermediate model of XBOM-OpenC2 represents the operational context through four main concepts: resource, identity, dependency, and operational link. Using an internal model allows us to be independent of a specific XBOM format and allows us to serialize it to a variety of formats. Figure~\ref{fig:context-model} shows the relationships between our four core concepts and their mapping in the CycloneDX format.

\emph{Resources} are instances of a generic network service associated with a discriminated resource type. Resources include applications, execution environments (e.g., operating systems), hosts, network nodes and functions, APIs, clouds, networks, containers, pods, IoT devices, virtual machines, servers, and web services.

\emph{Identity} is represented by a structured service identifier (SId) containing type, subtype, domain, namespace, name, and version where applicable. The same SId is rendered deterministically as a human-readable CycloneDX \texttt{bom-ref}. Stable identity is essential because the functional topology is produced by multiple consumers that do not share memory.

\emph{Dependencies} capture compositional or management hierarchy, for example, controller $\rightarrow$ pod $\rightarrow$ container. They map to CycloneDX's top-level dependency graph.

\emph{Operational links} model relationships that are not reducible to containment. A link has a type such as hosting, packet flow, control, protection, containment, or endpoint association. Its \emph{peer} entries identify related resources and may include the remote OpenC2 consumer capable of expanding that resource. For instance, a virtual machine may expose a packet-flow link to a remote service; the corresponding peer identifies that service and, when available, the OpenC2 consumer that can be queried to retrieve its own XBOM.

CycloneDX natively represents components, services, and dependencies, but not every XBOM subtype or operational relation. The implementation therefore uses namespaced properties such as \lstinline{otupy:type} and type-specific keys. Link and peer metadata are attached to the resource that owns the relation. This preserves schema validity while retaining information needed for graph stitching. The trade-off is that generic CycloneDX consumers can parse the document but require XBOM semantics to interpret the custom properties.

\subsection{Cross-XBOM linking}

A single actuator might not have complete visibility over the entire infrastructure. Cross-layer discovery therefore follows references. A resource in one XBOM can reference a peer through an SId that matches the peer's \lstinline{bom-ref} in another XBOM. When available, the peer metadata also includes the endpoint of the corresponding OpenC2 consumer. CycloneDX \lstinline{bom-link} URIs provide the cross-document reference, while the additional peer metadata enables the producer to identify and contact the consumer responsible for the referenced resource.

The mechanism depends on a nontrivial governance assumption: independently operating actuators must derive the same SId for the same resource. A syntactically valid reference is useless if one domain names a virtual machine by platform UUID and another by hostname. XBOM-OpenC2 provides the carrier and resolution mechanism, but a deployment still requires canonical identifier rules, alias handling, or an identity reconciliation service.

\subsection{Processing semantics and invariants}

The profile is intentionally small, but interoperability depends on more than field names. A conforming implementation must preserve four invariants. First, a successful \lstinline{query xbom} response contains an \lstinline{xbom} result even when discovery returns an empty inventory since an empty XBOM is different from an omitted result. Second, format selection is explicit at the protocol boundary and defaults to CycloneDX only when the target does not carry a format. Third, actuator addressing is evaluated before discovery, so
a consumer hosting multiple actuator instances does not accidentally expose the wrong administrative domain. Fourth, a fresh query reconstructs the in-memory inventory from an empty state; otherwise objects removed from the environment could survive across discovery cycles.

Algorithm~\ref{alg:processing} gives a format-independent pseudocode of the algorithm executed when a \lstinline{query} command is issued. The processing pipeline separates resource discovery from XBOM construction in two phases. First, we have a \emph{discovery phase}, which is platform-specific and collects resources and relationships from the target environment, whereas the \emph{assemble phase} converts the resulting intermediate model into the selected XBOM format. This separation also allows the conversion logic to be tested independently of the underlying infrastructure.

\begin{algorithm}[ht]
    \caption{Context query processing.}
    \label{alg:processing}
    
    \KwIn{OpenC2 command $cmd$}
    \KwOut{XBOM result}

    \smallskip

    \If{($cmd.action$, $cmd.target$)\text{ is not a valid pair}}{
    \Return{error}\;
    }
    \If{($cmd.args$, $cmd.target$) \text{are invalid options}}{
        \Return{error}\;
    }
    \If{$command.actuator \ne current\_actuator$}{
        \Return{error}\;
    }
    $f \gets command.target.format$\;
    \If{$f$ is undefined}{
        $f \gets \textsc{CycloneDX}$\;
    }
    \If{$command.args.cached \wedge \textsc{Cache}[f]$ exists}{
        \Return{\textsc{OK}(\textsc{XBOM\_RESULT}($f$, $\textsc{Cache}[f]$))}\;
    }
    $(services, links) \gets \textsc{Discover}()$\;
    $xbom \gets \textsc{NewXBOM}(f)$\;
    $index \gets \emptyset$\;
    \ForEach{$s \in services$}{
        $x \gets \textsc{MapResource}(f,s)$\;
        \textsc{Add}($xbom,x$)\;
        $index[s.sid] \gets \textsc{Reference}(x)$\;
    }
    \ForEach{$s \in services$}{
        \textsc{AddDependencies}($xbom,s,index$)\;
    }
    \ForEach{$l \in links$}{
        \textsc{AddLinkProperties}($xbom,l,index$)\;
    }
    \textsc{ValidateSchema}($xbom$)\;
    $\textsc{Cache}[f] \gets xbom$\;
    \Return{\textsc{OK}(\textsc{XBOM\_RESULT}($f,bom$))}\;

    \medskip
\end{algorithm}

\textsc{discover} populates the format-independent context model, \textsc{NewXBOM} instantiates the selected representation, \textsc{reference} associates internal SIds with representation-specific identifiers, while \textsc{AddDependencies} and \textsc{AddLinkProperties} translate structural and operational relationships, respectively. Finally, \textsc{ValidateSchema} validates the XBOM schema to ensure its compatibility.

\section{Implementation}\label{sec:implementation}

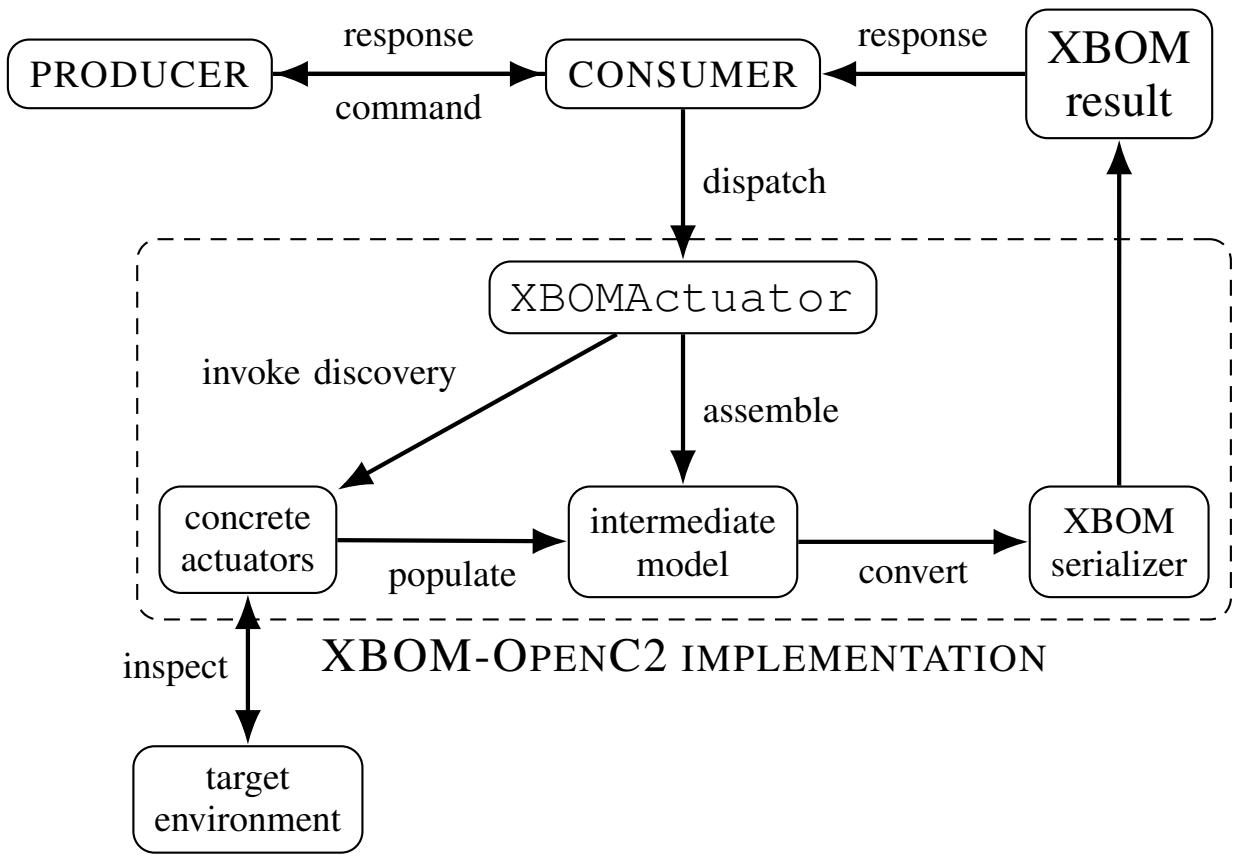
\begin{figure}[ht]
    \centering
    \begin{tikzpicture}[
        font=\small,
        >=Latex,
        block/.style={draw, rounded corners, align=center, inner sep=4pt},
        smallblock/.style={draw, rounded corners, align=center, font=\scriptsize, inner sep=4pt},
        group/.style={draw, densely dashed, rounded corners, inner sep=4pt},
        arrow/.style={->, thick},
        biarrow/.style={<->, thick}
    ]
        \node[block] (producer) {\textsc{producer}};
        \node[block, right=18mm of producer] (consumer) {\textsc{consumer}};
        \node[block, below=of consumer] (base) {\lstinline{XBOMActuator}};
        \node[smallblock, below left=of base] (collectors) {concrete\\actuators};
        \node[smallblock, below=of base] (model) {intermediate\\model};
        \node[smallblock, below right=of base] (formats) {XBOM\\serializer};
        \node[smallblock, below=of collectors] (platforms) {target\\environment};
        \node[block, right=13.5mm of consumer] (result) {XBOM\\result};
        
        \draw[arrow] (producer) -- node[below,font=\scriptsize]{command} (consumer);
        \draw[arrow] (consumer) -- node[right,font=\scriptsize]{dispatch} (base);
        \draw[arrow] (base) -- node[above left, font=\scriptsize]{invoke discovery} (collectors);
        \draw[biarrow] (platforms) -- node[left,font=\scriptsize]{inspect} (collectors);
        \draw[arrow] (collectors) -- node[below,font=\scriptsize]{populate} (model);
        \draw[arrow] (base) -- node[right,font=\scriptsize]{assemble} (model);
        \draw[arrow] (model) -- node[below,font=\scriptsize]{convert} (formats);
        \draw[arrow] (formats.north) -- (result.south);
        \draw[arrow] (result) -- node[above,font=\scriptsize]{response} (consumer);
        \draw[arrow] (consumer) -- node[above,font=\scriptsize]{response}(producer);
        
        \node[
            group,
            fit=(base)(collectors)(model)(formats),
            label={[font=\small\scshape]below:XBOM-OpenC2 implementation}
        ] {};
        \end{tikzpicture}
    \caption{Workflow of the XBOM-OpenC2 implementation.}
    \label{fig:workflow}
    \end{figure}

Figure~\ref{fig:workflow} summarizes the implementation workflow of XBOM-OpenC2. The OpenC2 producer sends commands to an OpenC2 consumer, which validates and dispatches them to \lstinline{XBOMActuator}, our actuator. This component coordinates cache management, discovery, and XBOM assembly, while concrete actuator implementations interact with platform-specific sources such as Kubernetes, OpenStack, Docker, local hosts, Open5GS, or static files. The discovered information is normalized into a format-independent intermediate model containing resources, identities, dependencies, and operational links. Finally, an XBOM serialization layer converts this model into the requested representation (we currently only support CycloneDX), which is then embedded in the OpenC2 response and returned to the producer.

Concrete actuators implement environment-specific discovery logic while sharing the command-processing and XBOM-construction mechanisms provided by \lstinline{XBOMActuator}. Each actuator populates the common intermediate model with resources and links, independently of the APIs or mechanisms used to collect them. The current implementation includes the following actuators:

\begin{itemize}
    \item \emph{File actuator}. It loads resources and relationships from static configuration files. It is useful for representing manually defined resources or systems that do not expose a queryable management API.
    \item \emph{Open5GS actuator}. It reads Open5GS deployment manifests and configuration files to reconstruct a 5G core, including its mobile and data networks, network functions, and their relationships with the infrastructure hosting them.
    \item \emph{Kubernetes actuator}. It queries the Kubernetes API to discover cluster nodes, controllers, pods, containers, services, and networks. It also reconstructs management dependencies, such as controller $\rightarrow$ pod $\rightarrow$ container, as well as the links among workloads, hosts, and networks.
    \item \emph{Host actuator}. It inspects a Linux host to expose information that is normally hidden from higher orchestration layers, including network namespaces, virtual Ethernet pairs, bridges, VXLAN tunnels, routing functions, and the local operating system.
    \item \emph{OpenStack actuator}. It queries OpenStack services to discover the IaaS (Infrastructure-as-a-Service) layer, including virtual machines, hypervisors, Neutron networks and routers, and the management services associated with the cloud infrastructure.
    \item \emph{Docker actuator}. It provides a Docker-specific discovery implementation and translates the collected environment into the same intermediate resource model used by the other actuators.
\end{itemize}

This diversity of collectors illustrates an important property of the architecture: platform-specific discovery is confined to concrete actuators, whereas identity management, relationship representation, XBOM construction, serialization, and OpenC2 interaction are common across all implementations.

\subsection{Deterministic mapping and round-trip fidelity}

Table~\ref{tab:mapping} condenses the mapping rules used by the adapter. The principal distinction is operational: concrete or executable artifacts are represented as CycloneDX components, whereas capabilities consumed through an interface are represented as services.  For example, applications, containers, hosts, virtual machines, pods, and IoT devices become components; clouds, APIs, networks, and network functions become services. The exact CycloneDX component type is selected by the concrete XBOM subtype, while \lstinline{otupy:type} attribute preserves the source-model discriminator.

\begin{table}[ht]
    \caption{Mapping from the intermediate graph to CycloneDX.}
    \lstset{basicstyle=\ttfamily\footnotesize}
    \label{tab:mapping}
    \centering
    \setlength{\tabcolsep}{3pt}
    \begin{tabular}{@{}p{0.28\columnwidth}p{0.28\columnwidth}p{0.38\columnwidth}@{}}
        \toprule
        \textsc{XBOM object} & \textsc{CycloneDX object} & \textsc{fidelity mechanism}\\
        \midrule
        application, container, host, VM, pod, IoT & \lstinline{component} & native type where available; subtype and platform fields as namespaced properties\\
        cloud, API, network, network function & \lstinline{service} & native name, description, endpoints, and provider; domain fields as properties\\
        SId & \lstinline{bom-ref} & deterministic textual rendering; used as local graph key\\
        subservice or composition edge & top-level \lstinline{dependencies} & parent reference paired with a \lstinline{dependsOn} adjacency list\\
        operational link & owner properties & link identifier, type, role, and description under \lstinline{otupy:link}\\
        peer & link properties/XBOM link & peer SId, role, and optional remote consumer locator\\
        format discriminator & OpenC2 result field & selects the concrete decoder before object reconstruction\\
        \bottomrule
    \end{tabular}
\end{table}

The mapping is injective only with respect to the fields explicitly carried by the adapter.  Generic CycloneDX tooling can retain unknown properties, but it does not automatically understand the semantics of, for example, a hosting link or a Linux bridge port.  Conversely, round-trip reconstruction must not infer source-model facts solely from a generic CycloneDX type because several
XBOM classes can legitimately share that type.  The \lstinline{otupy:type} discriminator and namespaced field paths therefore form part of the profile's semantic contract, not presentation metadata.

A useful correctness property is \emph{reference closure}: every local reference appearing in dependencies or operational links must point to a resource that is actually present in the same BOM. The three-phase construction enforces this property by creating all resources and assigning their \lstinline{bom-ref} identifiers before any relationships are emitted. External references are excluded from this constraint, but they must provide either a CycloneDX BOM-link or sufficient consumer metadata to support deferred resolution. Schema validation checks the document's structural validity, whereas reference closure and discriminator preservation ensure consistency with the XBOM application semantics.

\subsection{Producer-side graph stitching}

Each actuator provides only a partial view of the target infrastructure. The producer therefore can combine the XBOMs returned by multiple actuators into a larger cross-layer graph. To do so, it indexes the resources contained in each document and resolves dependencies and operational links against the corresponding identifiers.

Local references are resolved within the current XBOM. References to external resources are instead matched against XBOMs that have already been retrieved. If a peer also provides the endpoint of a remote OpenC2 consumer, the producer may issue an additional \lstinline{query xbom} command to obtain the missing context and extend the graph.

The traversal must account for cycles and overlapping views, since different actuators may observe the same resource or refer back to one another. The producer therefore keeps track of already-processed XBOMs and queried consumers and avoids inserting duplicate relationships. References that cannot be resolved immediately are retained rather than discarded, since they may correspond to temporarily unreachable resources, insufficiently authorized consumers, or resources described by XBOMs that have not yet been retrieved.

This stitching process is lightweight compared with environment discovery, as it primarily involves indexing resources and resolving their relationships. Its correctness, however, depends on consistent resource identifiers across independently operated actuators.

\section{Evaluation}\label{sec:evaluation}

Our evaluation process addresses three questions:
\begin{enumerate}[label=\(\text{RQ}_{\arabic*}\), leftmargin=*]
    \item Can the proposed approach correctly represent and exchange context across heterogeneous infrastructures?
    \item Can multiple actuators reconstruct a coherent cross-layer topology?
    \item What additional latency does a standardized XBOM representation introduce compared with the CTXD profile?
\end{enumerate}

\subsection{Functional correctness}

To answer $RQ_1$, we assessed both implementation correctness and the ability of heterogeneous collectors to populate and exchange the common context representation. The implementation was tested with Python 3.13.12 and pytest 9.0.2. The suite contains 25 BOM-creation tests, 65 discovery/data-model tests, and 30 actuator tests. All 120 passed. Cases cover type validation, invalid values, format factories, feature queries, unsupported features and actions, actuator-specifier mismatch, fresh and cached XBOM queries, and response reconstruction.

\subsection{Cross-layer functionality}

To answer $RQ_2$, eight consumers were deployed across a five-layer edge-to-cloud environment. The scenario comprises an IoT terminal accessing an HTTP service through a 5G network, with Open5GS functions running as Kubernetes workloads, the Kubernetes cluster hosted on three virtual machines, and those VMs managed by OpenStack. Two file actuators provide high-level context, while dedicated Open5GS, Kubernetes, host, and OpenStack actuators discover the mobile core, orchestration layer, Linux networking, and IaaS infrastructure, respectively. A producer sequentially issued an HTTP OpenC2 query to each consumer and stored the returned XBOMs for subsequent cross-layer composition.

Table~\ref{tab:inventory} reports the discovered graph. The eight BOMs jointly contain 25 components, 42 services, 41 dependencies, and 77 operational links. Kubernetes contributes the densest inventory, while host actuators expose networking details that are invisible to the cluster API. The cross-layer spine resolves the terminal to the 5G network, the mobile functions to Kubernetes applications, the cluster to its hosts, and each host to its OpenStack VM.

\begin{table}[ht]
    \caption{Inventory produced in the functional experiment.}
    \label{tab:inventory}
    \centering
    \scriptsize
    \begin{tabular}{lrrrr}
        \toprule
        \textsc{actuator} & \textsc{components} & \textsc{services} & \textsc{dependencies} & \textsc{links}\\
        \midrule
        File (mobile user) & 1 & 0 & 0 & 2 \\
        File (web server) & 0 & 1 & 0 & 0 \\
        Open5GS & 0 & 2 & 0 & 7 \\
        Kubernetes & 15 & 13 & 16 & 26 \\
        host (kube0) & 2 & 6 & 7 & 10 \\
        host (kube1) & 1 & 5 & 5 & 9 \\
        host (kube2) & 1 & 5 & 5 & 9 \\
        OpenStack & 5 & 10 & 8 & 14 \\
        \midrule
        \textsc{total} & \emph{25} & \emph{42} & \emph{41} & \emph{77}\\
        \bottomrule
    \end{tabular}
\end{table}

The result demonstrates collection independence: static YAML files, Open5GS manifests, the Kubernetes API, Linux networking inspection, and the OpenStack SDK all yield the same profile representation.

\subsection{Performance}

For $RQ_3$, execution time was measured across nine stages: request encoding, HTTP preparation, request transmission and decoding, resource discovery, CycloneDX conversion, response construction, response transmission, producer-side decoding, and final processing. The same query was executed sequentially 100 times for each combination of profile (CTXD and XBOM) and actuator (OpenStack and Kubernetes) in an otherwise idle environment. 

Table~\ref{tab:perf} reports the six stages most relevant to the comparison between the CTXD and XBOM actuators; the remaining three stages are omitted for brevity. For OpenStack, resource discovery dominates execution time, at approximately 4.9--5.2 s, and exhibits substantial variability, with an XBOM maximum of 13.05 s. CycloneDX construction adds only 6.01 ms, while producer-side decoding increases from 5.86 ms for CTXD to 28.91 ms for XBOM. Although the XBOM mean round-trip time is 301.75 ms lower than CTXD, this difference is attributable to a 331.24\,ms reduction in the shared discovery stage and therefore does not indicate that XBOM is faster. For Kubernetes, discovery is more stable, and the effect of the additional representation layer is clearer. CycloneDX construction adds 54.89 ms, response decoding increases from 41.26 ms to 221.14 ms, and network delivery adds 5.25 ms. Overall, the mean round-trip time increases from 2476.14 ms to 2702.59 ms, corresponding to an overhead of 226.45 ms, or 9.15\%.

\begin{table*}[ht]
    \caption{Mean latency by stage (in milliseconds).}
    \label{tab:perf}
    \centering
    \scriptsize
    \begin{tabular}{lrrrrrrrr}
        \toprule
        & \multicolumn{3}{c}{\textsc{OpenStack}} & \multicolumn{3}{c}{\textsc{Kubernetes}}\\
        \cmidrule(lr){2-4}\cmidrule(lr){5-7}
        \textsc{stage} & \textsc{XBOM} & \textsc{CTXD} & $\Delta$ & \textsc{XBOM} & \textsc{CTXD} & $\Delta$\\
        \midrule
        request encode & 0.082 & 0.075 & +0.007 & 0.140 & 0.082 & +0.058\\
        request net/decode & 1.279 & 1.364 & -0.085 &  1.354 & 1.384 & -0.030\\
        resource discovery & 4890.114 & 5221.356 & -331.241 & 2400.615 & 2414.179 & -13.564\\
        CycloneDX conversion & 6.012 & 0 & +6.012 & 54.889 & 0 & +54.889\\
        response network & 3.811 & 3.311 & +0.500 & 24.335 & 19.088 & +5.247\\
        response decoding & 28.913 & 5.858 & +23.055 & 221.141 & 41.259 & +179.882\\
        \midrule
        total round trip & 4930.292 & 5232.040 & -301.748 & 2702.590 & 2476.140 & +226.450\\
        \bottomrule
    \end{tabular}
\end{table*}

These measurements indicate that standards compliance is not free, but the added cost is concentrated and explainable. For discovery operations already dominated by multi-second control-plane calls, a few hundred milliseconds may be acceptable. However, that conclusion depends on the application: it would not automatically hold for high-frequency monitoring, event-driven refresh, or large federated inventories.

\section{Discussion}\label{sec:discussion}

The evaluation highlights the main architectural benefit of XBOM-OpenC2: separation of concerns. OpenC2 defines how context discovery is requested; concrete actuators define how platform-specific information is collected; the
intermediate model captures resources and relationships independently of their source; and format adapters determine how this information is represented and exchanged. This separation enabled heterogeneous collection mechanisms to participate in the same discovery workflow without coupling collectors to CycloneDX or to a specific transport representation.

\subsection{Limitations}

Several aspects remain open. First, cross-XBOM linking relies on stable identifiers generated independently by multiple actuators. In the current prototype, identifier generation is coordinated, whereas real deployments
would require canonical naming rules, provider-qualified identifiers, alias management, or reconciliation mechanisms.

Second, the current \lstinline{cached} Boolean provides only coarse control over freshness. A production profile should associate cached XBOMs with timestamps, validity intervals, provenance information, and explicit invalidation policies.

Third, the current approach returns a complete XBOM in a single response. While adequate for the evaluated scenarios, this design may not scale to large or frequently changing infrastructures. Pagination, incremental or delta XBOMs,
compression, and streaming are natural extensions for larger deployments.

Fourth, CycloneDX properties provide a convenient mechanism for representing XBOM-specific information that is not natively supported by the standard. However, generic CycloneDX consumers can preserve these properties without
necessarily understanding their semantics. A shared XBOM property vocabulary, or future native extensions to CycloneDX, would improve semantic interoperability.

Finally, format independence has so far been demonstrated architecturally rather than experimentally. Implementing an additional representation, such as SPDX 3.x, would test whether resource types, operational links, service hierarchies, and cross-document references can be translated without semantic loss. The resource model could also be extended to cover currently missing or incomplete categories, including storage systems, databases, message brokers, identity services, load balancers, DNS, DHCP, VPNs, proxies, and intrusion-detection systems.

\subsection{Security Analysis}

XBOM documents are security-relevant assets because they may expose software versions, management endpoints, network addresses, topology, tenancy boundaries, and the location of security functions. The prototype evaluation was conducted in an otherwise idle laboratory environment and did not involve an active adversary. The analysis below therefore identifies security requirements and risks at design level rather than providing empirical security guarantees.

XBOM exchange crosses several trust boundaries. The producer selects the actuator to query; the consumer authenticates and authorizes the request; the concrete actuator accesses a local management or control plane; and the
resulting XBOM may contain references to additional consumers. Network location alone is therefore insufficient as a trust signal. Consistently with zero-trust principles, authorization should be based on authenticated
identities and protected resources and reevaluated for each request \cite{nist800207}. The OpenC2 HTTPS transfer specification provides the transport-level security integration point, but deployment policies must still
bind authenticated identities to profiles, actuator instances, targets, and the information each requester is allowed to retrieve \cite{oasis-https}. Recent work has addressed this problem by integrating OAuth~2.0-based identity
management and fine-grained authorization into OpenC2, including support for cross-domain delegation and automated controllers \cite{poidomani2026delegation}.

Table~\ref{tab:security} summarizes the principal threats associated with operational XBOM exchange and the corresponding mitigation requirements. These controls were not experimentally evaluated in the current prototype.

\begin{table*}[ht]
    \caption{Threats introduced or amplified by operational XBOM exchange.}
    \label{tab:security}
    \centering
    \scriptsize
    \setlength{\tabcolsep}{4pt}
    \begin{tabular}{@{}p{0.18\textwidth}p{0.30\textwidth}p{0.44\textwidth}@{}}
        \toprule
        \textsc{threat} & \textsc{consequence} & \textsc{required control}\\
        \midrule
        unauthorized inventory query &
        disclosure of versions, endpoints, topology, and administrative relationships &
        mutual authentication; authorization scoped to actuator, target, and requested fields; least-privilege filtered views; audit records\\
        response alteration or substitution &
        the producer builds its view from falsified resources or is redirected toward malicious follow-up queries &
        authenticated secure transport; request--response correlation; schema and semantic validation; optional document signatures and provenance metadata\\
        replay or stale cache &
        removed resources remain visible, and decisions are based on obsolete context &
        generation timestamps, cache age or TTL, explicit freshness policies, invalidation mechanisms, and monotonic XBOM versioning\\
        malicious peer locator &
        server-side request forgery, traversal outside the intended federation, or recursive query loops &
        endpoint allowlists or trust registries; binding between endpoint identity and peer assertion; depth, cycle, timeout, and fan-out limits\\
        oversized or adversarial XBOM &
        memory exhaustion, high parsing cost, deeply nested properties, or log amplification &
        payload and element-count limits; bounded or streaming parsing; schema validation; property-length limits; fail-closed decoding\\
        over-privileged local collector &
        compromise of the actuator exposes cloud or cluster control-plane capabilities &
        dedicated read-only service accounts, minimal API scopes, isolation between collection and response logic, and credential rotation\\
        identifier collision or alias drift &
        unrelated resources are incorrectly joined, or identical resources fail to be matched across XBOMs &
        provider-qualified identifiers, canonicalization rules, collision detection, signed alias assertions, and explicit handling of unresolved references\\
        \bottomrule
    \end{tabular}
\end{table*}

The most profile-specific risk concerns recursive discovery. A peer locator is not merely descriptive topology information: it may also indicate where additional context can be retrieved. A producer should therefore never
dereference such a locator solely because it appears in a schema-valid XBOM. Before issuing a follow-up query, the producer should verify that the endpoint belongs to an admitted trust domain, restrict the allowed protocol and
destination, authenticate the remote consumer, and enforce limits on recursion depth, fan-out, and execution time. Recursive graph expansion should thus be treated as a policy-controlled federation mechanism rather than as arbitrary
endpoint traversal.

Selective disclosure is equally important. The same actuator may serve requesters with different privileges, such as a local orchestrator, an infrastructure provider, and a tenant. Authorization should therefore constrain
the intermediate model before XBOM assembly. Filtering only after serialization can leave dangling references or expose sensitive values through custom properties. The resulting reduced graph should subsequently be checked
for reference closure. If document signing is adopted, signatures should be generated only after the authorized view has been constructed.

Cache handling must also incorporate authorization context. An XBOM generated for a privileged requester must not be reused for a less-privileged requester, even if both commands address the same actuator and use the same format. Cache
entries should therefore distinguish at least the actuator, format, requester or policy class, disclosure scope, and generation epoch, while exposing sufficient freshness metadata for the producer to assess whether reuse is
acceptable.

\subsection{Threats to Validity}

The following threats delimit the scope of the evaluation and identify the main factors that may affect the interpretation and generalizability of the results.

\emph{Internal validity}. The trials were executed sequentially rather than randomized or interleaved, so differences in control-plane load or cache state may have influenced the comparison between profiles. Timing instrumentation
may also introduce a small overhead, although the same mechanism was applied consistently to all configurations.

\emph{Construct validity}. CTXD is used as the baseline for comparison because it is the direct predecessor of XBOM-OpenC2 and follows the same overall discovery workflow. However, end-to-end latency also includes resource discovery,
network transfer, and response processing. Stage-level measurements were therefore used to isolate the main costs introduced specifically by XBOM-OpenC2, namely conversion, transport, and reconstruction.

\emph{External validity}. The evaluation is limited to one OpenStack deployment, one Kubernetes cluster, one Open5GS topology, three Linux hosts, and a single producer. It does not cover concurrent requests, multi-tenant
deployments, WAN conditions, large-scale inventories, cache pressure, failure scenarios, adversarial payloads, or independently developed consumers.

\emph{Semantic validity}. The experiment assumes coordinated SId generation across actuators. It therefore validates cross-XBOM linking under consistent naming, but does not demonstrate interoperability across independently
administered domains. Such deployments would require shared canonicalization rules, alias management, and explicit conflict-resolution mechanisms.

\section{Related Work}\label{sec:related}

The closest work to XBOM-OpenC2 is the Context Discovery Actuator Profile (CTXD), which introduced the use of OpenC2 for discovering services and their relationships across digital service chains \cite{tanzarella2025context}. CTXD demonstrated that context discovery can be integrated into the OpenC2 producer--consumer model, but it relied on a profile-specific representation of the discovered context. XBOM-OpenC2 builds on this approach by introducing
a format-independent intermediate model and by mapping the discovered context to a standardized XBOM representation, with explicit support for heterogeneous resources, dependencies, operational links, and cross-layer references.

An OASIS OpenC2 work item has explored an actuator profile for retrieving Software Bills of Materials\footnote{\url{https://github.com/oasis-tcs/openc2-ap-sbom}} and its scope is primarily limited to software inventory retrieval. In contrast, XBOM-OpenC2 targets broader operational context, including applications, services, containers, hosts, virtual machines, networks, orchestration objects, and their relationships. The contribution therefore goes beyond remote BOM retrieval by enabling the construction of a cross-layer infrastructure graph.

Empirical work on SBOMs has primarily investigated adoption and use in software supply chains. For example, Nocera \emph{et al.} studied SBOM adoption in public software repositories and reported that adoption remains
limited \cite{nocera2023sbom}. XBOM-OpenC2 addresses a different problem: using BOM abstractions to represent live operational infrastructure rather than build-time software composition. This introduces requirements for stable cross-layer identity, runtime relationships, freshness, and controlled discovery across administrative boundaries.

Finally, cloud and orchestration platforms already expose detailed local state through their APIs. XBOM-OpenC2 complements these interfaces by normalizing their heterogeneous outputs into a common OpenC2 profile and resource model, enabling producers to combine partial views without relying on platform-specific schemas.

\section{Conclusion}\label{sec:conclusion}

XBOM-OpenC2 extends the OpenC2 producer--consumer model with standards-based context discovery. A producer can request a fresh or cached inventory, a consumer can collect local state through platform-specific mechanisms, and the result is returned as a CycloneDX 1.7 graph containing components, services, dependencies, links, and cross-layer references. The implementation passed multiple unit tests and composed a variety of XBOMs across five infrastructure layers.

The work supports the feasibility of using XBOM standards as an exchange layer for operational cloud context. The evidence does not yet support claims of production scalability or cross-organization semantic interoperability. The next research steps are reproducible release of raw measurements, concurrent and failure-oriented experiments, identifier governance, privacy-preserving partial views, incremental exchange, and a second format implementation.

\section*{Acknowledgments}

The authors would like to thank Fabio Lorenzato for the work carried out on the prototype implementation and for the technical support provided during its development.

This project has received funding from the European Union’s Horizon Europe Research and Innovation Programme under grant agreement No. 101168144. The views and opinions expressed are those of the authors only and do not necessarily reflect those of the European Union or the European Cybersecurity Competence Centre. Neither the European Union nor the granting authority can be held responsible.

\bibliographystyle{IEEEtran}
\bibliography{references}

\end{document}